\documentclass[11pt]{article}

\usepackage{comment}
\usepackage{PaperStyle}

\usepackage{booktabs}

\usepackage[normalem]{ulem}

\title{\Large\sffamily\bfseries%
A Unique Potential Maximizer Need Not Be Robust\thanks{%
All remaining errors are our own.}}
\author{%
Tetsuya Hoshino%
\thanks{Kyoto University. Email: \texttt{tetsuyahoshino137@gmail.com}}\and%
Takashi Ui%
\thanks{Kanagawa University and Hitotsubashi University. Email: \texttt{takashi.ui@r.hit-u.ac.jp}}}
\date{\today}

\begin{document}
\maketitle%
\begin{abstract}
\noindent%
We construct a potential game in which the unique potential maximizer is {\em not} robust 
to all elaborations. For arbitrarily small $\varepsilon > 0$, the game admits an $\varepsilon$-elaboration with a unique Bayesian Nash equilibrium in which the potential maximizer is played with probability zero. This is the first example to demonstrate that the singleton-valued notion of robustness to canonical elaborations is strictly weaker than that of robustness to all elaborations. 
\end{abstract}

\clearpage
\onehalfspacing%
\section{Introduction}
\label{sec:introduction}
Consider a complete-information game in which all players have an identical payoff function, that is, an identical interest game. Assume that the game has multiple equilibria and that one of them uniquely maximizes the identical payoff. Then this equilibrium is a natural candidate for the predicted outcome. In this note, we ask whether such an equilibrium is robust to a small amount of incomplete information about payoffs in the sense of \citet{kajii1997robustness}, and show that it need not be.

\citet{kajii1997robustness} formalize the concept of robustness using an $\varepsilon$-elaboration of the original game. An $\varepsilon$-elaboration is an incomplete-information game with the same players and action sets as the original game, in which, with probability at least $1-\varepsilon$, every player has the original payoff function and knows it. We call such a player's type normal. An action profile is robust to all elaborations if, for every $\delta>0$, every $\varepsilon$-elaboration with sufficiently small $\varepsilon>0$ has a Bayesian Nash equilibrium (BNE) in which the action profile is played with probability at least $1-\delta$.

It is known that the unique maximizer of the identical payoff satisfies a weaker notion of robustness introduced by \citet{kajii1997survey,kajii2020refinements}. They use a special class of elaborations, called canonical elaborations, in which a player has a strictly dominant action whenever she does not have the original payoff function. An action profile is robust to canonical elaborations if, for every $\delta>0$, every canonical $\varepsilon$-elaboration with sufficiently small $\varepsilon>0$ has a BNE in which the action profile is played with probability at least $1-\delta$. \citet{ui2001robust} shows that the unique maximizer of the identical payoff is robust to canonical elaborations, but leaves open whether this maximizer is also robust to all elaborations.

\citet{takahashi2020nonequivalence} gives a partial answer to this question by adopting the set-valued notion of robustness \citep{morris2005generalized}. Takahashi's example is the minimal diversity game \citep{balkenborg2016strategic}, an identical interest game with six action profiles that maximize the identical payoff. The set of all distributions over these six maximizers is robust to canonical elaborations but not to all elaborations. Because the game has six maximizers, the example does not settle whether a unique maximizer is robust to all elaborations. \citet[p.~55]{takahashi2020nonequivalence} acknowledges that this question remains open.

We settle the question left open by \citet{ui2001robust} and \citet{takahashi2020nonequivalence}. This note constructs a three-player identical interest game with a unique maximizer and a sequence of $\varepsilon$-elaborations, with $\varepsilon$ tending to zero, each of which has a unique BNE, and this BNE assigns probability zero to the maximizer.\footnote{\citet{pram2019equivalence} shows that the two notions are equivalent when the solution concept for $\varepsilon$-elaborations is agent-normal-form correlated equilibrium. Our example demonstrates that this equivalence fails when the solution concept is BNE. \citet{morris2025incomplete} discuss why the solution concept should allow for correlation when the original game itself is an incomplete information game.} In the game, each of players 1 and 2 chooses an action from 0, 1, and 2, and they incur a loss if their actions match. Player~0 can choose a risky action or a safe action, and the safe action partially insures against the loss from the action match. Player~0 can also choose an action called a report, which is 0, 1, or 2, and a report changes the identical payoff so that a match no longer matters and player 1 can gain by moving away from the report. Player 1 also has an action 3, which yields a bonus if player 2 chooses 1, counts as a match otherwise, and is costly if player~0 chooses the safe action. The unique maximizer is the profile in which player 1 chooses action 3, player 2 chooses 1, and player~0 chooses the risky action.

The elaborations arrange types along a chain, as in the email game of \citet{rubinstein1989electronic}, starting from a type of player~0 for which the safe action is strictly dominant. The elaborations also contain non-normal types of player~0 that are paid for correctly predicting player 1's action and have no strictly dominant action, so the elaborations are not canonical. At the start of the chain, a normal type of player 1 assigns sufficiently high probability to the type of player~0 that always chooses the safe action, so she does not choose action 3, which is costly under the safe action. She therefore chooses one of the actions 0, 1, and 2. If her action were predictable, the predicting types would report it and she would gain by moving away from it, so she chooses each of these actions with equal probability. Whatever action player 2 chooses, the two actions then match with probability one third, so the next type of player~0 in the chain, a normal type, also prefers the safe action. The same argument applies to the next type of player 1, and so on along the chain. Consequently, in the unique BNE, every normal type of player~0 chooses the safe action, player 1 never chooses action 3, and the maximizer receives probability zero. Moreover, as $\varepsilon$ tends to zero, the distribution of action profiles in the unique BNE converges to the Nash equilibrium of the original game in which players 1 and 2 choose each of the actions 0, 1, and 2 with equal probability and player~0 chooses the safe action, which is the Pareto-worst Nash equilibrium of the original game.

The example also answers a question raised by \citet*[][footnote~5]{morris2023strict}. Their Theorem~1 implies that a unique potential maximizer of a supermodular game is strictly robust, a property stronger than robustness to all elaborations, and they note that it is not known whether supermodularity is indispensable. Our example shows that it is, even in identical interest games.

\section{Preliminaries}
\label{sec:preliminaries}
\subsection{Potential Games and Elaborations}
\label{sec:games}
A complete-information game consists of a finite set $I$ of players, a finite set $A = \prod_{i \in I} A_i$ of action profiles, and a payoff function profile $\mathbf{g} = (g_i)_{i \in I}$, where $g_i: A \to \R$ denotes player $i$'s payoff function. Suppressing the sets $I$ and $A$, we denote by $\mathbf{g}$ the (complete-information) game.

A game $\mathbf{g}$ is said to be a \emph{potential game} \citep{monderer1996potential} if there exists a function $v: A \to \R$, called a \emph{potential}, such that for each $i \in I$, $a_i, a_i' \in A_i$, and $a_{-i} \in A_{-i} = \prod_{j \neq i} A_j$,
\begin{align*}
g_i(a_i, a_{-i}) - g_i(a_i', a_{-i}) =
v(a_i, a_{-i}) - v(a_i', a_{-i}).
\end{align*}
Note that a potential is unique up to an additive constant \citep[][Lemma~2.7]{monderer1996potential}. For any potentials $v,v'$ of the game $\mathbf{g}$, their argmax sets coincide with each other: $\argmax_a \{v(a)\} = \argmax_a \{v'(a)\}$. We call an element of the argmax set a \emph{potential maximizer}. 
We call a game $\mathbf{g}$ an \emph{identical interest game} if it is a potential game with a potential $v$ and all players' payoffs are given by the potential: $g_i = v$ for all $i \in I$.

An \emph{elaboration} of a game $\mathbf{g}$ is an incomplete-information game consisting of $I$ and $A$, a countable set $T_i$ of types for each $i \in I$, a bounded payoff function $u_i: A \times T \to \R$ for each $i \in I$, and a common prior $P \in \Delta(T)$, where $T = \prod_{i \in I} T_i$ denotes the set of type profiles.\footnote{Let $\Delta(X)$ denote the set of probability distributions on a countable set $X$.} We write $T_{-i} = \prod_{j \neq i} T_j$ and $t = (t_i, t_{-i})$. 
We assume that every type has positive marginal probability: $P(\{t_i\} \times T_{-i}) > 0$ for all $i \in I$ and $t_i \in T_i$. We write $P(t_{-i} \mid t_i) = P(t_i, t_{-i}) / P(\{t_i\} \times T_{-i})$ for the conditional probability. We denote the elaboration by $(\mathbf{u}, P)$, with the payoff function profile $\mathbf{u} = (u_i)_{i \in I}$.\footnote{We treat the type sets as a part of an elaboration as in \citet{takahashi2020nonequivalence}, while \citet{ui2001robust} fixes them. Theorem~\ref{thm:main} also holds for fixed countably infinite type sets (Remark~\ref{rem:fixed_types}).}

For an elaboration $(\mathbf{u}, P)$, we define a strategy of player $i$ as a function $\sigma_i: T_i \to \Delta(A_i)$, where $\sigma_i(a_i \mid t_i)$ denotes the probability that type $t_i$ chooses action $a_i$. For a strategy profile $\sigma = (\sigma_i)_{i \in I}$, we write $\sigma(a \mid t) = \prod_{i \in I} \sigma_i(a_i \mid t_i)$ and $\sigma_{-i}(a_{-i} \mid t_{-i}) = \prod_{j \neq i} \sigma_j(a_j \mid t_j)$. The \emph{conditional expected payoff} of type $t_i$ of player $i$ from action $a_i$ is
\begin{align*}
U_i(a_i,\sigma_{-i} \mid t_i) =
\sum_{t_{-i} \in T_{-i}} P(t_{-i} \mid t_i) \sum_{a_{-i} \in A_{-i}} \sigma_{-i}(a_{-i} \mid t_{-i}) u_i((a_i, a_{-i}), (t_i, t_{-i})).
\end{align*}
A strategy profile $\sigma$ is a \emph{Bayesian Nash equilibrium} (BNE) if, for each $i \in I$ and $t_i \in T_i$, 
\begin{align*}
\supp(\sigma_i(\cdot \mid t_i)) \subseteq 
\argmax_{a_i \in A_i} \{U_i(a_i,\sigma_{-i} \mid t_i)\}.
\end{align*}
A strategy profile $\sigma$ induces the action distribution $\sigma_P \in \Delta(A)$ given by $\sigma_P(a) = \sum_{t \in T} P(t) \sigma(a \mid t)$ for all $a\in A$.

\subsection{Robustness}
\label{sec:robustness}
Fix a game $\mathbf{g}$ and its elaboration $(\mathbf{u}, P)$. A type $t_i \in T_i$ is \emph{normal} if $u_i(a, (t_i, t_{-i})) = g_i(a)$ for each $a \in A$ and $t_{-i} \in T_{-i}$ such that $P(t_i, t_{-i}) > 0$. That is, a normal type knows that her payoff function is given by $g_i$. Let $T_i^{u_i}$ denote the set of normal types of player $i$, and let $T^{\mathbf{u}} = \prod_{i \in I} T_i^{u_i}$. For any $\varepsilon \in [0, 1]$, we call the elaboration $(\mathbf{u}, P)$ an \emph{$\varepsilon$-elaboration} of the game $\mathbf{g}$ if $P(T^{\mathbf{u}}) \ge 1 - \varepsilon$.\footnote{Both \citet[]{ui2001robust} and \citet[]{takahashi2020nonequivalence} require that $P(T^{\mathbf{u}}) = 1 - \varepsilon$, defining robustness by considering all sufficiently small $\varepsilon$. Our formulation simplifies Definition~\ref{def:robust} without changing either notion of robustness.}

We call a type $t_i \in T_i \setminus T_i^{u_i}$ a \emph{commitment type} if it has a strictly dominant action: there exists $a_i^{t_i} \in A_i$ such that for all $a_i \in A_i \setminus \{a_i^{t_i}\}$, $a_{-i} \in A_{-i}$, and $t_{-i} \in T_{-i}$ such that $P(t_i, t_{-i}) > 0$,
\begin{align*}
u_i((a_i^{t_i}, a_{-i}), (t_i, t_{-i})) >
u_i((a_i, a_{-i}), (t_i, t_{-i})).
\end{align*}
The elaboration $(\mathbf{u}, P)$ is called \emph{canonical} if every non-normal type is a commitment type.

\begin{definition}[\citealp{kajii1997robustness, kajii1997survey, kajii2020refinements}]\label{def:robust}
In a game $\mathbf{g}$, an action profile $a^* \in A$ is \emph{robust to all} (resp.\ \emph{canonical}) \emph{elaborations} if, for every $\delta > 0$, there exists $\varepsilon \in (0, 1]$ such that every (resp.\ every canonical) $\varepsilon$-elaboration of the game $\mathbf{g}$ has a BNE $\sigma$ such that $\sigma_P(a^*) \ge 1 - \delta$.
\end{definition}

\citet{ui2001robust} shows that a unique potential maximizer is robust to canonical elaborations. 

\setcounter{theorem}{-1}
\begin{theorem}[{\citealp{ui2001robust}}]\label{thm:ui}
For each potential game $\mathbf{g}$ with potential $v$, if there exists a unique potential maximizer $a^*$ then $a^*$ is robust to canonical elaborations.
\end{theorem}

\section{Main Result}
\subsection{A Unique Potential Maximizer Need Not Be Robust}
\begin{theorem}\label{thm:main}
There exists an identical interest game $\mathbf{g}$ whose unique potential maximizer $a^*$ is not robust to all elaborations.
\end{theorem}

Our proof is by construction. We define an identical interest game $\mathbf{g}$ and its $\varepsilon_n$-elaboration such that $\varepsilon_n = 2/(2n+1) \to 0$ as $n \to \infty$. This elaboration has a unique BNE, in which the unique potential maximizer $a^*$ is played with probability zero.

\subsection{Proof}
\subsubsection{Identical Interest Game}
\label{sec:game}
There are three players, so $I = \{0,1,2\}$, and their action sets are $A_1 = \{0,1,2,3\}$, $A_2 = \{0,1,2\}$, and $A_0 = \{\mathsf{R},\mathsf{S},0,1,2\}$. For player~0, $\mathsf{R}$ denotes the \emph{risky} action and $\mathsf{S}$ denotes the \emph{safe} action, and we call player~0's actions $0$, $1$, and $2$ \emph{reports}. For an action $j \in \{0,1,2\}$, we take $j \pm 1$ modulo~$3$. We write action profiles as $a=(a_1,a_2,a_0)$.

We construct an identical interest game $\mathbf{g}$ whose common payoff function $v$ is given in Table~\ref{tab:payoffs}.

\begin{table}[H]
\centering
\renewcommand{\arraystretch}{1}
\begin{tabular*}{\linewidth}{@{\extracolsep{\fill}}c@{\hspace{.75em}}*{4}{ccc@{\hspace{1.5em}}} ccc@{}}
\toprule
$a_0$ & \multicolumn{3}{c@{\hspace{.65em}}}{Risky $\mathsf{R}$}
      & \multicolumn{3}{c@{\hspace{.65em}}}{Safe $\mathsf{S}$}
      & \multicolumn{3}{c@{\hspace{.65em}}}{Report $0$}
      & \multicolumn{3}{c@{\hspace{.65em}}}{Report $1$}
      & \multicolumn{3}{c}{Report $2$} \\
\cmidrule(l{1pt}r{9pt}){2-4}%
\cmidrule(l{1pt}r{9pt}){5-7}%
\cmidrule(l{1pt}r{9pt}){8-10}%
\cmidrule(l{1pt}r{9pt}){11-13}%
\cmidrule(l{1pt}r{1pt}){14-16}
$a_1 \backslash a_2$ &  $0$ &  $1$ &  $2$   & $0$ & $1$ & $2$   &  $0$ &  $1$ &  $2$   &  $0$ &  $1$ & $2$   & $0$ &  $1$ &  $2$ \\
\midrule
$0$                  & $-6$ &  $7$ &  $7$   & $6$ & $7$ & $7$   &  $0$ &  $1$ &  $0$   &  $1$ &  $1$ & $2$   & $0$ & $-1$ & $-1$ \\
$1$                  &  $7$ & $-6$ &  $7$   & $7$ & $6$ & $7$   & $-1$ &  $0$ & $-1$   &  $0$ &  $0$ & $1$   & $2$ &  $1$ &  $1$ \\
$2$                  &  $7$ &  $7$ & $-6$   & $7$ & $7$ & $6$   &  $1$ &  $2$ &  $1$   & $-1$ & $-1$ & $0$   & $1$ &  $0$ &  $0$ \\
$3$                  & $-6$ &  $8$ & $-6$   & $3$ & $5$ & $3$   &  $0$ &  $1$ &  $0$   &  $0$ &  $0$ & $1$   & $1$ &  $0$ &  $0$ \\
\bottomrule
\end{tabular*}
\caption{Common payoffs $v(a_1,a_2,a_0)$}
\label{tab:payoffs}
\end{table}

First, suppose that player~0 chooses action $\mathsf{R}$ or $\mathsf{S}$. If player~1 chooses an action $j \in \{0,1,2\}$ and player~2 chooses a different action, the common payoff is $7$. If player~2 chooses the same action $j$, the two actions \emph{match}, and the common payoff falls to $-6$ under $\mathsf{R}$ but only to $6$ under $\mathsf{S}$. 
Thus, $\mathsf{S}$ is less risky than $\mathsf{R}$ because it makes a match less costly.
If player~1 chooses action~$3$, the common payoff is $7$ plus a ``bonus'' of $1$ when $a_2 = 1$, and it equals the payoff for a match when $a_2 \neq 1$. Under $\mathsf{S}$, however, action~$3$ also incurs a ``cost'' of $3$. Therefore, under $\mathsf{R}$, action~$3$ yields $7+1=8$ if $a_2=1$ and $-6$ if $a_2\neq 1$. Under $\mathsf{S}$, it yields $8-3=5$ if $a_2=1$ and $6-3=3$ if $a_2\neq 1$. This means that action~$3$ can yield the highest payoff, $8$, under $\mathsf{R}$, but it is worse under $\mathsf{S}$ than each of player~1's other actions, which yield at least $6$.

Second, suppose that player~0 chooses a report $a_0 \in \{0,1,2\}$. 
A match then no longer matters, and the common payoff is the sum of rewards minus penalties, which are determined by the report and the actions of players~1 and~2. Player~1's action $a_1=a_0-1$ earns a reward of $1$, and $a_1=a_0+1$ incurs a penalty of $1$, while $a_1=a_0$ and $a_1=3$ do neither. Player~2's action $a_2=a_0+1$ earns a reward of $1$, and $a_2\neq a_0+1$ earns no reward. For example, under report~$0$, player~1's action~$2$ and player~2's action~$1$ each earn a reward of $1$ (because $2=0-1$ modulo~$3$ and $1=0+1$), so the action profile $(a_1,a_2,a_0)=(2,1,0)$ yields a common payoff of $2$.
Table~\ref{tab:reports} summarizes these rewards and penalties.

\begin{table}[H]
\centering
\begin{tabular}{lccc}
\toprule
                  & Report~$0$ & Report~$1$ & Report~$2$ \\
\midrule
Reward ($+1$) if  & $a_1=2$    & $a_1=0$    & $a_1=1$    \\
Penalty ($-1$) if & $a_1=1$    & $a_1=2$    & $a_1=0$    \\
Reward ($+1$) if  & $a_2=1$    & $a_2=2$    & $a_2=0$    \\
\bottomrule
\end{tabular}
\caption{Rewards and penalties for players~1 and~2 under each report}
\label{tab:reports}
\end{table}

Consider Nash equilibria of this \emph{complete-information} game $\mathbf{g}$. This game has a unique potential maximizer $a^* = (3,1,\mathsf{R})$, which is a strict Nash equilibrium with payoff $8$. A direct calculation shows that every other Nash equilibrium is of one of two kinds. In the first kind, player~1 does not choose action~$3$ and the actions of players~1 and~2 never match, so the payoff is $7$. In the second kind, players~1 and~2 mix uniformly over $\{0,1,2\}$ and player~0 chooses $\mathsf{S}$, so the payoff is $7-1/3=20/3$. The latter is therefore the Pareto-worst Nash equilibrium.

Note that player~0 will never choose any report $a_0=0,1,2$ in any Nash equilibrium because every report is strictly dominated by the safe action $\mathsf{S}$. 
However, we will construct an elaboration such that, in the unique Bayesian Nash equilibrium of the elaboration, a non-normal type of player~0 chooses a report $a_0 \in \{0,1,2\}$ with positive probability.

\subsubsection{Elaboration}
\label{sec:elaboration}
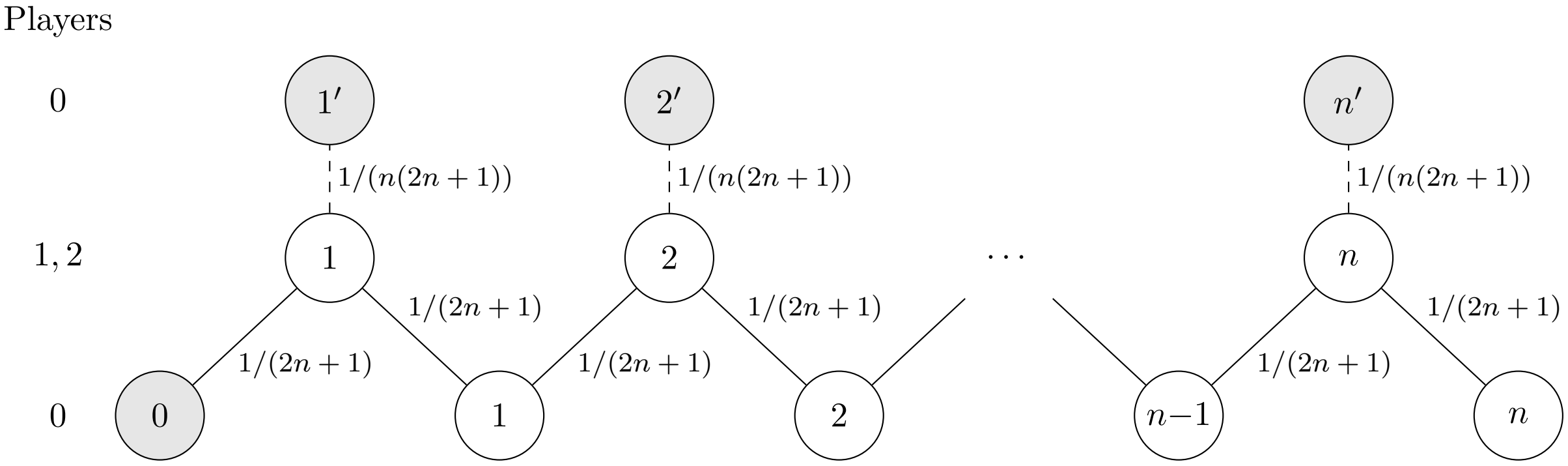
\begin{figure}[t]
\centering%
\begin{tikzpicture}[
    x=34.5mm,
    y=16mm,
    every node/.style={font=\small},
    type/.style={
        circle, draw,
        minimum size=9mm,
        inner sep=0.5pt
    },
    nonnormal/.style={
        type,
        fill=black!10
    },
    probability/.style={
        font=\scriptsize,
        inner sep=0pt,
        xshift=2pt
    }
]

\node at (0.2, 1.5) {Players};
\node at (0.2, 1)    {$0$};
\node at (0.2, 0)    {$1,2$};
\node at (0.2, -1)   {$0$};

\node[nonnormal] (top-1) at (1, 1) {$1'$};
\node[nonnormal] (top-2) at (2, 1) {$2'$};
\node[nonnormal] (top-n) at (4, 1) {$n'$};

\node[type] (mid-1) at (1, 0) {$1$};
\node[type] (mid-2) at (2, 0) {$2$};
\node[circle, minimum size=12mm] (dots) at (3, 0) {$\cdots$};
\node[type] (mid-n) at (4, 0) {$n$};

\node[nonnormal] (bot-0)    at (0.5, -1) {$0$};
\node[type]      (bot-1)    at (1.5, -1) {$1$};
\node[type]      (bot-2)    at (2.5, -1) {$2$};
\node[type]      (bot-prev) at (3.5, -1) {$n{-}1$};
\node[type]      (bot-n)    at (4.5, -1) {$n$};

\foreach \current/\previous in {1/0, 2/1, n/prev} {
    \draw[dashed] (mid-\current)
        -- node[probability, anchor=west] {$1/(n(2n+1))$}
        (top-\current);
    \draw (bot-\previous)
        -- node[probability, anchor=north west, pos=0.36] {$1/(2n+1)$}
        (mid-\current);
    \draw (mid-\current)
        -- node[probability, anchor=south west, pos=0.36] {$1/(2n+1)$}
        (bot-\current);
}

\draw (bot-2)    -- (dots);
\draw (bot-prev) -- (dots);

\end{tikzpicture}
\caption{The common prior}
\smallskip\parbox{\textwidth}{\footnotesize\textbf{Note:}~Each edge specifies a type profile, labeled with its probability. Blank types are normal, and shaded types are non-normal.}%
\label{fig:types}
\end{figure}

We construct an elaboration $(\mathbf{u},P)$. First, we define type sets and a common prior. Fix $n \ge 2$. Players~1 and~2 have the type sets $T_1 = T_2 = \{1,\ldots,n\}$, and player~0 has the type set $T_0 = \{0,1,\ldots,n\} \cup \{1',\ldots,n'\}$. We call the types $t_0 \in \{1',\ldots,n'\}$ \emph{predicting types}. We write type profiles as $t=(t_1,t_2,t_0)$. The common prior $P \in \Delta(T)$ assigns positive probability only to the following type profiles (Figure~\ref{fig:types}): for each $k=1,\ldots,n$,
\begin{align}\label{eq:prior}
P(k,k,k-1) = P(k,k,k) = \frac{1}{2n+1},
\qquad%
P(k,k,k') = \frac{1}{n(2n+1)}.
\end{align}
Note that each type has positive probability.

Players~1 and~2 always have the same type. Since each type $k$ of players~1 and~2 has probability $1/n$, types $t_1=k$ and $t_2=k$ assign probability $n/(2n+1)$ to each of $t_0=k-1$ and $t_0=k$, and probability $1/(2n+1)$ to $t_0=k'$. Conversely, for any $k=1,\ldots,n-1$, type $t_0=k$ assigns probability $1/2$ to each of the type profiles $(k,k,k)$ and $(k+1,k+1,k)$. Type $t_0 = 0$ knows that players~1 and~2 are of type~$1$, type $t_0 = n$ knows that they are of type~$n$, and the predicting type $t_0=k'$ knows that they are of type~$k$.

Second, we define payoffs. All types of players~1 and~2 and types $t_0=1,\ldots,n$ of player~0 are normal types, who have the (common) payoff function $v$. Type $t_0=0$ of player~0 is a commitment type with the strictly dominant action $\mathsf{S}$.

Predicting types are neither normal nor commitment types, and their payoffs are as follows. A predicting type receives a payoff of $1$ from a report $a_0$ if $a_0 = a_1$ and $0$ otherwise, so no report is correct if player~1 chooses action~$3$. She receives $-1$ from $\mathsf{R}$ or $\mathsf{S}$, which are strictly dominated actions. Since the optimal report of a predicting type depends on the strategy of player~1, the elaboration is not canonical. When a predicting type chooses a report, players~1 and~2 still receive the payoff $v$ in Table~\ref{tab:payoffs}. Thus, every type $t_i$ of each player $i$ knows her own payoff function, since her payoffs are independent of the other players' types.

Note that non-normal types are player~0's type $t_0=0$ and predicting types $t_0=k'$. They appear only in the type profiles $(1, 1, 0)$ and $(k,k,k')$. Hence, $(\mathbf{u}, P)$ is an $\varepsilon_n$-elaboration, where the non-normal probability $\varepsilon_n = 1/(2n+1) + n \cdot 1/(n(2n+1)) = 2/(2n+1)$ tends to zero as $n \to \infty$.


The rewards and the penalty under reports prevent players~1 and~2 from choosing distinct actions in $\{0,1,2\}$ with probability one. Suppose that they choose such actions and that the predicting type correctly reports player~1's action $a_0 = a_1$. Then exactly one of them can raise the payoff by switching to the remaining action in $\{0,1,2\}$. Since such a switch creates no match, the payoff under $\mathsf{R}$ and $\mathsf{S}$ remains $7$. If the predicting type again reports player~1's action after each switch, the profitable deviations result in the following cycle of action profiles $(a_1,a_2)$:
\begin{align*}
(0,1) \to (2,1) \to (2,0) \to (1,0) \to (1,2) \to (0,2) \to (0,1).
\end{align*}
This cycle suggests that players~1 and~2 must mix, as we will formalize in Lemma~\ref{lem:uniform}.

\subsubsection{Unique Equilibrium}
\label{sec:bne}
\begin{figure}[t]
\centering%
\begin{tikzpicture}[
    x=34.5mm,
    y=16mm,
    every node/.style={font=\small},
    type/.style={
        circle, draw,
        minimum size=9mm,
        inner sep=0.5pt
    },
    nonnormal/.style={
        type,
        fill=black!10
    },
    behavior/.style={
        overlay,
        font=\scriptsize,
        inner sep=0pt,
        xshift=2pt,
        anchor=west,
        align=left
    },
    lemma/.style={
        font=\scriptsize,
        inner sep=0pt,
        xshift=2pt
    },
    contagion/.style={->, >=stealth, thick}
]

\node at (0.2, 1.5) {Players};
\node at (0.2, 1)    {$0$};
\node at (0.2, 0)    {$1,2$};
\node at (0.2, -1)   {$0$};

\node[nonnormal] (top-1) at (1, 1) {$1'$};
\node[nonnormal] (top-2) at (2, 1) {$2'$};
\node[nonnormal] (top-n) at (4, 1) {$n'$};

\node[type] (mid-1) at (1, 0) {$1$};
\node[type] (mid-2) at (2, 0) {$2$};
\node[circle, minimum size=12mm] (dots) at (3, 0) {$\cdots$};
\node[type] (mid-n) at (4, 0) {$n$};

\node[nonnormal] (bot-0)    at (0.5, -1) {$0$};
\node[type]      (bot-1)    at (1.5, -1) {$1$};
\node[type]      (bot-2)    at (2.5, -1) {$2$};
\node[type]      (bot-prev) at (3.5, -1) {$n{-}1$};
\node[type]      (bot-n)    at (4.5, -1) {$n$};

\foreach \k in {1, 2, n} {
    \node[behavior] at (top-\k.east) {uniform over\\$\{0,1,2\}$};
    \node[behavior] at (mid-\k.east) {uniform over\\$\{0,1,2\}$};
}
\foreach \k in {0, 1, 2, prev, n}
    \node[behavior] at (bot-\k.east) {$\mathsf{S}$};

\foreach \current/\previous in {1/0, 2/1, n/prev} {
    \draw[dashed] (mid-\current) -- (top-\current);
    \draw[contagion] (bot-\previous)
        -- node[lemma, anchor=north west, pos=0.33]
        {Lemmas~\ref{lem:action_three},~\ref{lem:uniform}}
        (mid-\current);
    \draw[contagion] (mid-\current)
        -- node[lemma, anchor=south west, pos=0.45]
        {Lemma~\ref{lem:safe}}
        (bot-\current);
}

\draw[contagion] (bot-2) -- (dots);
\draw[contagion] (dots)  -- (bot-prev);

\end{tikzpicture}
\caption{The unique BNE $\sigma^*$ and the contagion argument}
\smallskip\parbox{\textwidth}{\footnotesize\textbf{Note:}~The label to the right of each type shows its behavior under $\sigma^*$. The arrows show the contagion argument, which starts from type $t_0=0$, for which $\mathsf{S}$ is strictly dominant. Each arrow is labeled with the lemmas that determine the behavior of the type at its head from the behavior of the type at its tail. In the middle row, the arrows concern only player~1's types. The behavior of player~2's types and of the predicting types is determined last. The dashed lines represent the type profiles $(k,k,k')$, as in Figure~\ref{fig:types}. Blank types are normal, and shaded types are non-normal.}%
\label{fig:contagion}
\end{figure}
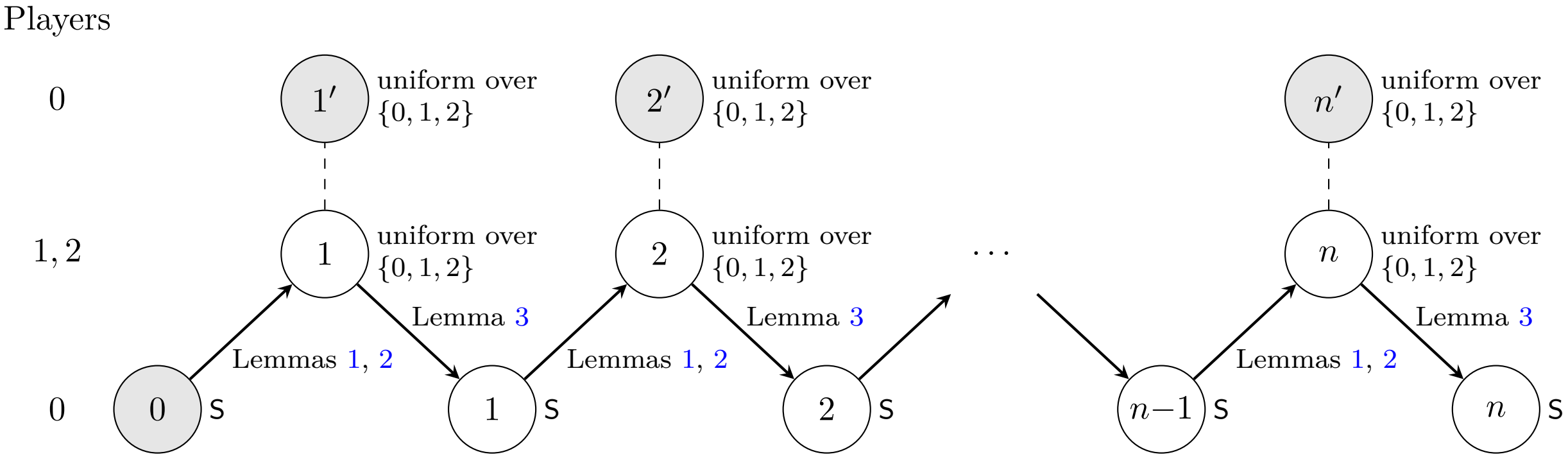

The following proposition shows that the $\varepsilon_n$-elaboration has a unique BNE, which Figure~\ref{fig:contagion} illustrates.

\begin{proposition}\label{prop:unique_bne}
Let $\sigma^*$ be the strategy profile in which every type of players~1 and~2 mixes uniformly over $\{0,1,2\}$, every type $t_0 \in \{0,1,\ldots,n\}$ chooses $\mathsf{S}$, and every predicting type mixes uniformly over the three reports, where $\sigma^*_P(a^*) = 0$ holds. For each $n \ge 2$, $\sigma^*$ is the unique BNE of the $\varepsilon_n$-elaboration $(\mathbf{u}, P)$ of $\mathbf{g}$. 
\end{proposition}

Proposition~\ref{prop:unique_bne} implies Theorem~\ref{thm:main} since the unique BNE places probability zero on the unique potential maximizer $a^*$.

\begin{proofof}{Theorem~\ref{thm:main}}
The game $\mathbf{g}$ in Section~\ref{sec:game} is a three-player identical interest game with the unique potential maximizer $a^*$. Fix $\delta \in (0, 1)$. For every $\varepsilon \in (0, 1]$, choose any $n \ge 2$ such that $\varepsilon_n \le \varepsilon$. The corresponding elaboration is an $\varepsilon$-elaboration of $\mathbf{g}$, and by Proposition~\ref{prop:unique_bne}, its unique BNE $\sigma^*$ satisfies $\sigma^*_P(a^*) = 0 < 1-\delta$. Hence $a^*$ is not robust to all elaborations in $\mathbf{g}$.
\end{proofof}

The rest of this section proves Proposition~\ref{prop:unique_bne}. 
Since the type sets and the action sets are finite, $(\mathbf{u}, P)$ has a BNE. 
Let $\sigma$ be a BNE of $(\mathbf{u}, P)$.
It suffices to show that $\sigma=\sigma^*$. 

Type $t_0 = 0$ chooses the strictly dominant action $\mathsf{S}$. Every type $t_0 \in \{1,\ldots,n\}$, whose payoff function is $v$, chooses only $\mathsf{R}$ or $\mathsf{S}$, because $\mathsf{S}$ strictly dominates every report. Every predicting type chooses only reports, because every report yields at least $0$, whereas $\mathsf{R}$ and $\mathsf{S}$ yield $-1$.

Given that type $t_0=0$ chooses $\mathsf{S}$, we show that this choice spreads along the chain of types in Figure~\ref{fig:contagion}, from $t_0=0$ to $t_0=1$, then to $t_0=2$, and finally to $t_0=n$. Each link of the chain uses the following three lemmas, one after another, where $k\in \{1,\ldots,n\}$.
\begin{itemize}
\item Lemma~\ref{lem:action_three}: If type $t_0=k-1$ chooses $\mathsf{S}$, then type $t_1=k$ does not choose action~$3$.
\item Lemma~\ref{lem:uniform}: If type $t_1=k$ does not choose action~$3$, then type $t_1=k$ chooses each of the actions $0$, $1$, and $2$ with probability $1/3$.
\item Lemma~\ref{lem:safe}: If type $t_1=k$ chooses each of the actions $0$, $1$, and $2$ with probability $1/3$, then type $t_0=k$ chooses $\mathsf{S}$.
\end{itemize}

\begin{lemma}\label{lem:action_three}
Let $k\in\{1,\ldots,n\}$. If $\sigma_0(\mathsf{S} \mid k-1) = 1$, then the conditional expected payoff of type $t_1=k$ from action~$0$ exceeds that from action~$3$ by at least $(n-1)/(2n+1)$.
Hence type $t_1=k$ does not choose action~$3$.
\end{lemma}

\begin{proof}
Suppose that type $t_1=k$ replaces action~$3$ by action~$0$.
By Table~\ref{tab:payoffs}, under either $\mathsf{R}$ or $\mathsf{S}$, the switch is least favorable when $a_2 = 1$.
In this case, player~1 gives up the bonus of $1$ under either action but saves the cost of $3$ only under $\mathsf{S}$, so the payoff changes by $-1$ under $\mathsf{R}$ and by $2$ under $\mathsf{S}$.
For each report, the payoff change is independent of $a_2$ because the reward for player~2's action is unchanged.
Action~$3$ earns no reward and incurs no penalty, so the change is $0$, $1$, or $-1$ for reports~$0$, $1$, or $2$, respectively (Table~\ref{tab:reports}).
Hence the payoff change is at least $2$ at $t_0=k-1$ and at least $-1$ at both $t_0=k$ and $t_0=k'$.
By~\eqref{eq:prior}, the conditional expected payoff of type $t_1=k$ therefore increases by at least
\begin{align*}
\frac{n}{2n+1} \cdot 2 + 
\frac{n}{2n+1} \cdot (-1) + 
\frac{1}{2n+1} \cdot (-1) = 
\frac{n-1}{2n+1} > 0.
&\qedhere%
\end{align*}
\end{proof}

To prove Lemma~\ref{lem:uniform}, we compare the conditional expected payoffs of types $t_1=k$ and $t_2=k$ from the actions $0$, $1$, and $2$. Fix $k \in \{1,\ldots,n\}$ and an action $j \in \{0,1,2\}$. We first calculate the conditional expected payoff of type $t_1=k$ from action $j$, which is denoted by $U_1(j, \sigma_{-1} \mid k)$, by considering the following two cases.
\begin{itemize}
\item 
Suppose that player~0 is of type $t_0 \in \{k-1,k\}$, who chooses $\mathsf{R}$ or $\mathsf{S}$. By~\eqref{eq:prior}, type $t_1=k$ assigns probability $n/(2n+1)$ to each of these two types. By Table~\ref{tab:payoffs}, when type $t_1=k$ chooses action~$j$, her payoff is $7$ unless type $t_2=k$ also chooses $j$. 
A match reduces the payoff by $1$ under $\mathsf{S}$ (from $7$ to $6$) and by $13$ under $\mathsf{R}$ (from $7$ to $-6$). Given type $t_0$, a match therefore costs $1 + 12\sigma_0(\mathsf{R} \mid t_0)$ in expectation, and the expected payoff of type $t_1=k$ choosing action~$j$ is
\begin{align*}
7 - [1 + 12\sigma_0(\mathsf{R} \mid t_0)]\, \sigma_2(j \mid k).
\end{align*}
\item 
Suppose that player~0 is of the predicting type $t_0=k'$, who chooses a report. Type $t_1=k$ assigns probability $1/(2n+1)$ to this type. By Table~\ref{tab:reports}, action~$j$ of player~1 earns a reward when the report is $j+1$ and incurs a penalty when the report is $j-1$. The expected payoff of type $t_1=k$ choosing action~$j$ is therefore
\begin{align*}
\sigma_0(j+1 \mid k') - \sigma_0(j-1 \mid k')
\end{align*}
plus the expected reward for player~2's action, which does not depend on $j$.
\end{itemize}

The conditional expected payoff $U_1(j, \sigma_{-1} \mid k)$ is the average of the above expected payoffs, weighted by the probabilities that type $t_1=k$ assigns to the three types of player~0, and it is given by~\eqref{eq:interim_one} below. When $\sigma_1(3 \mid k) = 0$, a similar calculation for type $t_2=k$ gives~\eqref{eq:interim_two}, because action~$j$ of player~2 earns a reward when the report is $j-1$. 
\begin{align}
U_1(j, \sigma_{-1} \mid k) &=
K \sigma_2(j \mid k) + 
\frac{1}{2n+1} [\sigma_0(j+1 \mid k') - \sigma_0(j-1 \mid k')] + C_1,
\label{eq:interim_one}\\
U_2(j, \sigma_{-2} \mid k) &=
K \sigma_1(j \mid k) + 
\frac{1}{2n+1} \sigma_0(j-1 \mid k') + C_2,
\label{eq:interim_two}
\end{align}
where
\begin{align*}
K = -\frac{n}{2n+1} \sum_{t_0 \in \{k-1,k\}} [1 + 12\sigma_0(\mathsf{R} \mid t_0)] < 0.
\end{align*}
The constants $C_1$ and $C_2$ collect the terms that do not depend on $j$, namely, the payoff of $7$ without a match, weighted by $2n/(2n+1)$, and the expected rewards and penalties for the other player's action, weighted by $1/(2n+1)$.

Since $K < 0$, the first term in each of~\eqref{eq:interim_one} and~\eqref{eq:interim_two} is decreasing in the probability that the other player chooses action~$j$. This term reflects the expected cost of a match. The second term is the expected reward, net of any penalty, that action~$j$ earns from the report.

\begin{lemma}\label{lem:uniform}
Let $k\in\{1,\ldots,n\}$. If $\sigma_1(3 \mid k) = 0$, then $\sigma_1(j \mid k) = 1/3$ for all $j \in \{0,1,2\}$.
\end{lemma}

\begin{proof}
Suppose that $\sigma_1(3 \mid k) = 0$. Then, both~\eqref{eq:interim_one} and~\eqref{eq:interim_two} hold. For each $j \in \{0,1,2\}$, we write $p_j = \sigma_1(j \mid k)$, $q_j = \sigma_2(j \mid k)$, and $\rho_j = \sigma_0(j \mid k')$, and we write $U_i(j)$ for $U_i(j, \sigma_{-i} \mid k)$, where $i \in \{1,2\}$. 
The conditional expected payoff of the predicting type $t_0=k'$ from report~$j$ is $p_j$. Hence the predicting type reports only the most likely actions of type $t_1=k$. That is, $\rho_j > 0$ only if $p_j = \max_h p_h$.

Suppose, for a contradiction, that $p = (p_0,p_1,p_2)$ is not uniform. Then $p_j = \max_h p_h > p_{j-1}$ for some $j$, where $j-1$ is taken modulo~$3$. Since~\eqref{eq:interim_one},~\eqref{eq:interim_two}, and the condition on $\rho$ are invariant under cyclic permutations of $\{0,1,2\}$, we assume without loss of generality that $p_0 = \max_h p_h > p_2$. Then $\rho_2 = 0$ and $\rho_0 + \rho_1 = 1$. Since $K < 0$, we obtain the following four comparisons from~\eqref{eq:interim_one} and~\eqref{eq:interim_two}, where each line uses the equalities derived in the lines above it: 
\begin{align*}
U_2(2) - U_2(0) &=
-K (p_0 - p_2) + \rho_1/(2n+1) > 0,
&& \text{thus $q_0 = 0$,}\\
U_1(0) - U_1(1) &=
-K q_1 + 1/(2n+1) > 0,
&& \text{thus $p_1 = 0$ and $\rho_0 = 1$,}\\
U_2(1) - U_2(2) &=
-K p_2 + 1/(2n+1) > 0,
&& \text{thus $q_2 = 0$ and $q_1 = 1$,}\\
U_1(2) - U_1(0) &=
1/(2n+1) > 0,
&& \text{thus $p_0 = 0$.}
\end{align*}
In the second line, $\rho_0 = 1$ because $p_1 = 0$ and $p_2 < p_0$ leave action~$0$ as the only most likely action. The last line contradicts $p_0 = \max_h p_h$. Hence $p$ is uniform, that is, $\sigma_1(j \mid k) = 1/3$ for all $j \in \{0,1,2\}$.
\end{proof}

\begin{lemma}\label{lem:safe}
Let $k\in\{1,\ldots,n\}$. If $\sigma_1(j \mid k) = 1/3$ for all $j \in \{0,1,2\}$, then the conditional expected payoff of type $t_0=k$ from $\mathsf{S}$ exceeds that from $\mathsf{R}$ by at least $1/2$ if $k < n$, and by exactly $4$ if $k = n$.
Hence type $t_0=k$ chooses $\mathsf{S}$.
\end{lemma}

\begin{proof}
Suppose that type $t_0=k$ replaces $\mathsf{R}$ by $\mathsf{S}$. By Table~\ref{tab:payoffs}, if $a_1 \neq 3$, the payoff increases by $12$ when $a_1 = a_2$ and is unchanged otherwise. If $a_1 = 3$, the payoff can decrease by at most the cost of $3$. At the type profile $(k,k,k)$, type $t_1=k$ does not choose action~$3$, and since the players mix independently, $a_1 = a_2$ with probability $\sum_{j \in \{0,1,2\}} (1/3) \sigma_2(j \mid k) = 1/3$. Hence the expected payoff at this type profile increases by $4$. If $k < n$, type $t_0=k$ assigns probability $1/2$ to each of the type profiles $(k,k,k)$ and $(k+1,k+1,k)$, and at the latter the change is at least $-3$. Hence the conditional expected payoff increases by at least $(1/2) \cdot 4 + (1/2) \cdot (-3) = 1/2 > 0$. If $k = n$, type $t_0 = n$ assigns probability one to the type profile $(n, n, n)$, and the increase is $4$.
\end{proof}

We now prove Proposition~\ref{prop:unique_bne} using the three lemmas.
Type $t_0 = 0$ chooses the strictly dominant action $\mathsf{S}$, and this choice spreads to the types $t_0 = 1,2,\ldots,n$ by contagion. Let $k\in\{1,\ldots,n\}$, and suppose that type $t_0=k-1$ chooses $\mathsf{S}$. By Lemma~\ref{lem:action_three}, type $t_1=k$ does not choose action~$3$, so by Lemma~\ref{lem:uniform} it mixes uniformly over $\{0,1,2\}$. Since type $t_0=k$ chooses only $\mathsf{R}$ or $\mathsf{S}$, it then chooses $\mathsf{S}$ by Lemma~\ref{lem:safe}. By induction, every type $t_0 \in \{0,1,\ldots,n\}$ chooses $\mathsf{S}$, and every type of player~1 mixes uniformly over $\{0,1,2\}$.

It remains to determine the strategies of player~2 and the predicting types. Fix $k \in \{1,\ldots,n\}$. Since types $t_0=k-1$ and $t_0=k$ choose $\mathsf{S}$, we have $K=-2n/(2n+1)$. Type $t_1=k$ mixes uniformly in equilibrium and is therefore indifferent among actions $0$, $1$, and $2$. Hence, $U_1(j, \sigma_{-1} \mid k)$ in~\eqref{eq:interim_one} equals its average over $j$, which is $K/3+C_1$ since the reward and penalty
terms cancel.
Thus, for each $j \in \{0,1,2\}$,
\begin{align*}
\sigma_2(j \mid k) =
\frac{1}{3} + \frac{1}{2n} [\sigma_0(j+1 \mid k') - \sigma_0(j-1 \mid k')] \ge
\frac{1}{3} - \frac{1}{2n} > 0.
\end{align*}
Therefore, type $t_2=k$ chooses all three actions with positive probability and is indifferent among them. Since type $t_1=k$ mixes uniformly,~\eqref{eq:interim_two} implies that the predicting type $t_0=k'$ mixes uniformly over the three reports. The above equation then implies that type $t_2=k$ also mixes uniformly.

Hence, $\sigma = \sigma^*$. Since a BNE exists, $\sigma^*$ is the unique BNE. This completes the proof of Proposition~\ref{prop:unique_bne}.

\begin{remark}\label{rem:fixed_types}
\citet{ui2001robust} fixes a countable set of types for each player. Theorem~\ref{thm:main} also holds in that formulation, with countably infinite type sets. For any $n \ge 2$, let $r=1-1/n$, extend~\eqref{eq:prior} to all $k \ge 1$, and multiply the three probabilities for each $k$ by $r^{k-1}$. The probabilities then sum to one, $\varepsilon_n$ is unchanged, and so are the beliefs of types $t_1=k$ and $t_2=k$. Type $t_0=k$ with $k \ge 1$ assigns probabilities $1/(1+r)$ and $r/(1+r)$ to the type profiles $(k,k,k)$ and $(k+1,k+1,k)$, so the bound in Lemma~\ref{lem:safe} becomes $(4 - 3r)/(1+r) > 0$. The proof that every BNE equals $\sigma^*$ then applies. Existence no longer follows from finiteness, but the same computations show directly that $\sigma^*$ is a BNE.
\end{remark}

\begin{remark}\label{rem:correlation}
\citet{pram2019equivalence} shows that if we adopt agent-normal-form correlated equilibrium as the solution concept for $\varepsilon$-elaborations, then robustness to canonical elaborations is equivalent to robustness to all elaborations.
Since $a^*$ is robust to canonical elaborations by Theorem~\ref{thm:ui}, our $\varepsilon_n$-elaborations must admit a sequence of agent-normal-form correlated equilibria in which the probability of $a^*$ tends to one as $n\to\infty$.
We construct such a sequence. 
In an agent-normal-form correlated equilibrium, a mediator privately recommends an action to each type of each player.
In our construction, the mediator draws $j$ and $j'$ independently and uniformly from $\{0,1,2\}$, independently of the type profile, and recommends
\begin{itemize}
    \item $\mathsf{S}$ to type $t_0=0$,
    \item action~$j$ to type $t_1=1$,
    \item action~$j+1$ to type $t_2=1$,
    \item action~$3$ to each type $t_1=k$ with $k\ge 2$,
    \item action~$1$ to each type $t_2=k$ with $k\ge 2$,
    \item $\mathsf{R}$ to each normal type of player~0, and
    \item report~$j'$ to each predicting type.
\end{itemize}
It is straightforward to verify that no type of any player gains by deviating from the action recommended to her.
Hence, these recommendations form an agent-normal-form correlated equilibrium.
Moreover, by~\eqref{eq:prior}, the probability of $a^*$ is $2(n-1)/(2n+1)$, which tends to one as $n\to\infty$.
\end{remark}
\singlespacing
\bibliography{Reference}

@article{balkenborg2016strategic,
  title={Where strategic and evolutionary stability depart---A study of minimal diversity games},
  author={Balkenborg, Dieter and Vermeulen, Dries},
  journal={Mathematics of Operations Research},
  volume={41},
  number={1},
  pages={278--292},
  year={2016},
  publisher={INFORMS}
}

@article{kajii1997robustness,
  title={The robustness of equilibria to incomplete information},
  author={Kajii, Atsushi and Morris, Stephen},
  journal={Econometrica},
  volume={65},
  number={6},
  pages={1283--1309},
  year={1997}
}

@article{kajii1997survey,
  title={Refinements and higher order beliefs: A unified survey},
  author={Kajii, Atsushi and Morris, Stephen},
  note={Mimeo, University of Pennsylvania},
  year={1997}
}

@article{morris2005generalized,
  title={Generalized potentials and robust sets of equilibria},
  author={Morris, Stephen and Ui, Takashi},
  journal={Journal of Economic Theory},
  volume={124},
  number={1},
  pages={45--78},
  year={2005}
}

@article{takahashi2020nonequivalence,
  author={Takahashi, Satoru},
  title={Non-equivalence between all and canonical elaborations},
  journal={Japanese Economic Review},
  volume={71},
  pages={43--57},
  year={2020},
}

@article{morris2023strict,
  title={Strict robustness to incomplete information},
  author={Morris, Stephen and Oyama, Daisuke and Takahashi, Satoru},
  journal={Japanese Economic Review},
  volume={74},
  number={3},
  pages={357--376},
  year={2023},
  doi={10.1007/s42973-023-00136-3}
}

@article{kajii2020refinements,
  title={Refinements and higher-order beliefs: A unified survey},
  author={Kajii, Atsushi and Morris, Stephen},
  journal={Japanese Economic Review},
  volume={71},
  number={1},
  pages={7--34},
  year={2020},
}

@article{monderer1996potential,
  title={Potential games},
  author={Monderer, Dov and Shapley, Lloyd S.},
  journal={Games and Economic Behavior},
  volume={14},
  pages={124--143},
  year={1996}
}

@article{morris2025incomplete,
  title={Incomplete information robustness},
  author={Morris, Stephen and Ui, Takashi},
  journal={arXiv preprint arXiv:2502.19075},
  year={2025},
  note={Revised September 11, 2026},
  doi={10.48550/arXiv.2502.19075},
  url={https://arxiv.org/abs/2502.19075}
}

@article{rubinstein1989electronic,
  title={The electronic mail game: Strategic behavior under ``almost common knowledge''},
  author={Rubinstein, Ariel},
  journal={The American Economic Review},
  volume={79},
  number={3},
  pages={385--391},
  year={1989}
}

@article{ui2001robust,
  title={Robust equilibria of potential games},
  author={Ui, Takashi},
  journal={Econometrica},
  volume={69},
  number={5},
  pages={1373--1380},
  year={2001},
  doi={10.1111/1468-0262.00246}
}

@article{pram2019equivalence,
  title={On the equivalence of robustness to canonical and general elaborations},
  author={Pram, Kym},
  journal={Journal of Economic Theory},
  volume={180},
  pages={1--10},
  year={2019},
}
\end{document}